%% file: main.tex
\pdfoutput=1
\documentclass{preprint-article}

\usepackage[T1]{fontenc}
\usepackage{lmodern}
\usepackage{booktabs}
\usepackage{tabularx}
\usepackage{array}
\usepackage{ragged2e}
\usepackage{xurl}
\usepackage{microtype}
\microtypesetup{expansion=false}
\usepackage[scaled=0.88]{inconsolata}
\usepackage{graphicx}
\usepackage{xcolor}
\usepackage{tikz}
\usetikzlibrary{arrows.meta}

\makeatletter
\AtBeginDocument{}
\makeatother

\graphicspath{{figures/}}
\newcolumntype{L}[1]{>{\RaggedRight\arraybackslash}p{#1}}
\newcolumntype{Y}{>{\RaggedRight\arraybackslash}X}
\newcommand{\casecode}[1]{\textsf{#1}}
\newcommand{\methodname}[1]{\textsf{#1}}

\hypersetup{pdfauthor={Anton Sokolov},pdftitle={Testing Context Compression for Long AI Agent Runs: An Evidence-Retention Benchmark},pdfsubject={Preprint, version of 14 December 2026}}

\usepackage{pdfpages}
\lastpage{17}
\begin{document}

\journaltitle{Preprint}
\DOI{Version of 14 December 2026}
\copyrightyear{2026}
\pubyear{2026}
\appnotes{Research article}
\firstpage{1}

\title[Testing Context Compression for Agent Runs]{Testing Context Compression for Long AI Agent Runs: An Evidence-Retention Benchmark}

\author[1,$\ast$]{Anton Sokolov}
\authormark{Sokolov}
\address[1]{Tyche Institute, Tallinn, Estonia}
\corresp[$\ast$]{Corresponding author: Anton Sokolov, \href{mailto:anton.sokolov@tyche.institute}{anton.sokolov@tyche.institute}, ORCID \href{https://orcid.org/0000-0003-2452-7096}{https://orcid.org/0000-0003-2452-7096}. Present address: Department of Software Science, Tallinn University of Technology, Tallinn, Estonia.}

\input{sections/00-abstract}

\maketitle

\input{sections/01-intro}

\input{sections/02-related}
\input{sections/03-methods}
\input{sections/04-results}
\input{sections/05-discussion}
\input{sections/06-threats}
\input{sections/07-conclusions}
\label{body:end}
\input{sections/08-backmatter}

\includepdf[pages=-]{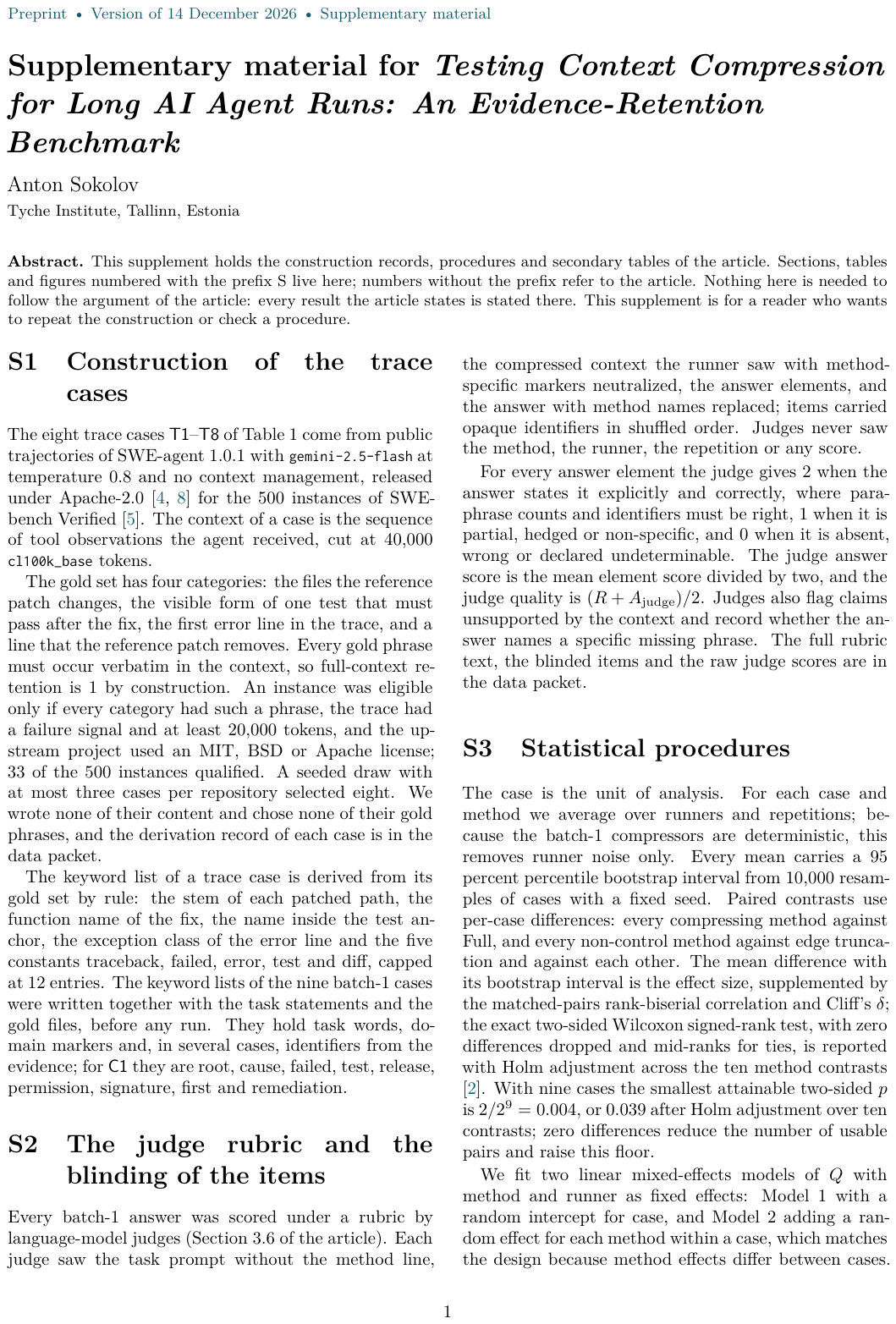}
\end{document}

%% file: sections/00-abstract.tex
\abstract{An AI agent that works on a task for hours reads far more than it was asked, and compressing that material decides what evidence it can still see. Tokens removed against a task score, the usual evaluation, does not say which evidence was lost or on what material. This article measures that quantity directly. Each case carries a gold set naming the evidence an answer must rest on; cases range from short documents to long public records of a coding agent at work. We hold every compressor to about the same savings, let agent command-line tools answer in one turn from the compressed material, and score the evidence that survived compression separately from the answer, by a lexical rule and by blind language-model judges, with two human raters reviewing the judges' verdicts on a sample. At the same savings the share of evidence kept ran from none to all of it, and which method kept most depended on where the evidence sat: marker-based filters kept marked logs and code, record-aware preservation kept structured records, no method kept more than about two thirds of the facts spread through prose, and positional truncation kept most of it in long agent records where the decisive names recur. A workload taxonomy with six predictions was frozen before a second batch of runs under two model tiers; analyzed together with the first, the method order reproduced under all four answering configurations on the cases both batches share; one prediction held as written, two held on answer quality but not on retention, one was inconclusive and two did not hold. A model-written summary of the agent records added names the records never contained, and a learned token pruner kept few phrases verbatim yet, by the lexical answer score, let the agent answer almost as well. The protocol, cases, gold sets, frozen predictions and the record of every run are released, so that others can measure their own compressors on their own material in the same terms.}


%% file: sections/01-intro.tex
\section{Introduction}\label{sec:intro}

AI coding and research agents now work on one task for a long time. Everything they read, files, logs, records, notes and tool output, stays in their context, the working material the model sees at each step, and it grows with every step until it outweighs the original request.

Compression is the natural answer: shortening the context before the model reads it promises to save money and time, and it also changes what the agent can see. A method that saves tokens by dropping the first failing test, the risky invoice row or the missing permission field makes the request smaller and, at the same time, the answer less complete and harder to audit. The usual way to evaluate a compressor is to report how many tokens it removed and how well a model performed afterwards. Task success is the right criterion in the end, but a success rate averaged over tasks does not say which evidence was lost, on which material, or whether a tie between two methods hides two different losses. This article measures that missing quantity directly: the share of the decisive evidence that survives compression, counted phrase by phrase on the compressor's output before any model reads it, at matched savings, with the agent tool that answers as part of the experimental unit. Its claim is that this measure, evidence retention, is what separates compressors that save the same number of tokens, and that at matched savings it depends on the form of the evidence as much as on the method.

Two kinds of compression need to be kept apart. Context-input compression shortens the material before the model reads it; prompt-compression libraries, proxy compressors and tool-output filters all work this way. In-loop compaction is what an agent does to its own history during a long session: the OpenHands condenser summarizes the middle of a history and leaves its two ends intact \citep{openhands2026condenser}, SWE-agent masks older observations \citep{yang2024sweagent}, and Claude Code and Codex CLI compact their own transcripts when the window fills (Section~\ref{sec:compaction}). A comparison of such strategies found the simplest one competitive \citep{lindenbauer2025complexitytrap}. Our main experiment evaluates context-input compression, with each runner answering in one turn from the compressed context; a separate arm asks whether the two command-line interfaces (CLIs) can have their own compaction measured in the same terms.

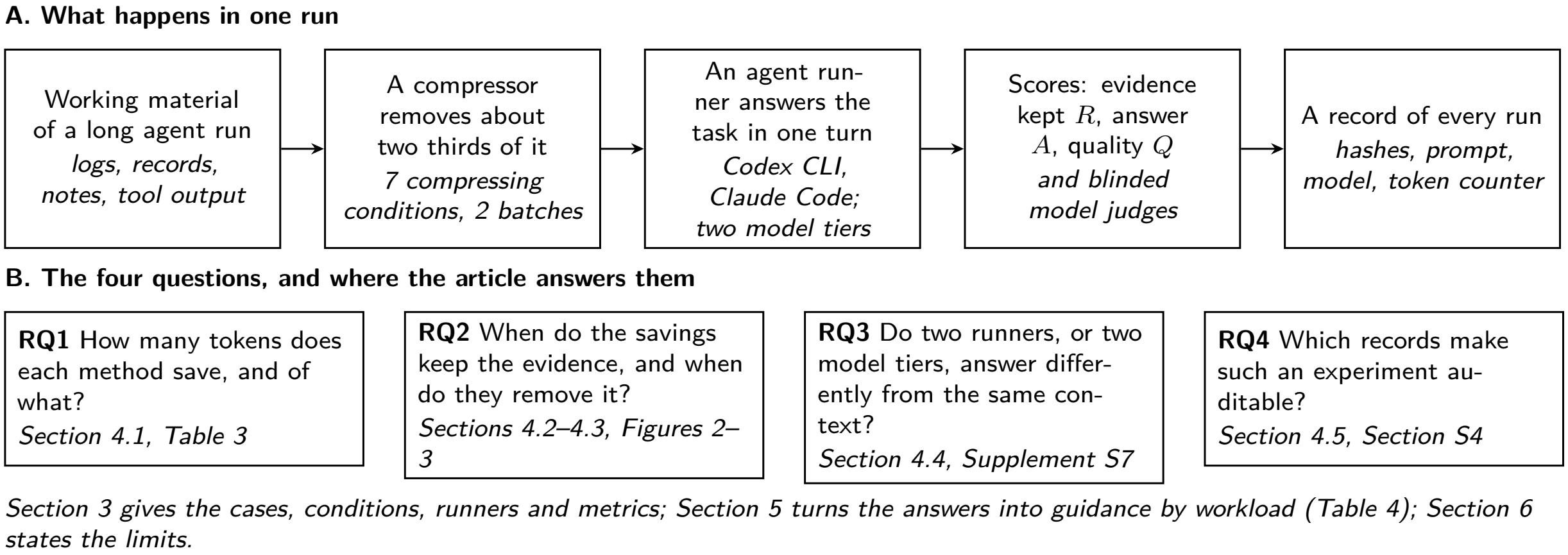
\begin{figure*}[t]
\centering
\resizebox{0.92\textwidth}{!}{\input{figures/overview-r3}}
\caption{What the study does, and where the article answers each question. (A) In every run a compressor shortens the working material of a case, an agent runner answers the task from the shortened material, and the answer is scored on the evidence that survived and on the answer elements it contains; every run leaves a record. (B) The four research questions, with the sections, figures and tables that answer them.\label{fig:overview}}
\end{figure*}

Figure~\ref{fig:overview} shows the study: every case consists of working material, a task and a gold set, the evidence phrases an answer needs and the elements a correct answer states; a compressor shortens the material, an agent runner answers from what is left, and the result is scored in two parts, the evidence that survived and the answer elements present. Four research questions organize the article. The second carries the main result; the other three set its denominator, test whether it depends on the agent tool, and specify the record that lets others check it:
\begin{enumerate}
\item[RQ1] How many tokens does each method save on the case material, and how does that compare with the runner's own token accounting?
\item[RQ2] When do high savings keep the evidence the task needs, and when do they remove it?
\item[RQ3] Do the two runners, or two model tiers under one runner, answer differently from the same compressed context?
\item[RQ4] Which records make such an experiment auditable and reproducible?
\end{enumerate}

\paragraph{What this article adds.} The article contributes an evidence-retention benchmark in three parts. The first is the measure: phrase-level retention on the compressor's output, with answer coverage scored separately, so that a lost phrase and a wrong answer are two findings rather than one average; the evaluations reviewed in Section~\ref{sec:related} score the model's output after compression, and the agent frameworks reviewed there compact their context by rule or by summary without reporting which task evidence they drop. The second is the comparison: a positional baseline, three rule-based filters, a learned token pruner and two model-written summaries, held to about the same savings on 17 cases, 8 of them public trajectories of a coding agent. At a matched budget savings did not predict retention, and the method that kept most changed with the form of the evidence; a workload taxonomy that says which method fits which material was frozen in writing, with six directional predictions, before a second batch of 1,360 runs tested it. The third is the record: a per-run record that let every answer be rescored under new definitions and judged blind after the runs were over, and that a second batch reproduced byte for byte for every deterministic cell.

%% file: figures/overview-r3.tex
\begin{tikzpicture}[
  x=1pt, y=1pt,
  pipebox/.style={font=\fontsize{8}{9.6}\selectfont\sffamily, draw, line width=0.6pt, inner xsep=4pt, inner ysep=3.5pt, align=center, text width=78pt, minimum height=62pt, anchor=north west},
  rqbox/.style={font=\fontsize{8}{9.6}\selectfont\sffamily, draw, line width=0.6pt, inner xsep=4pt, inner ysep=3.5pt, align=left, text width=104pt, minimum height=48pt, anchor=north west},
  arr/.style={-{Stealth[length=4pt, width=3.5pt]}, line width=0.6pt},
  lab/.style={font=\fontsize{8}{9.6}\selectfont\sffamily\bfseries, anchor=south west, inner sep=0pt},
]
\node[lab] at (0,116) {A. What happens in one run};
\node[pipebox] (ctx) at (0,110)   {Working material of a long agent run\\[1pt]{\itshape logs, records, notes, tool output}};
\node[pipebox] (cmp) at (100,110) {A compressor removes about two thirds of it\\[1pt]{\itshape 7 compressing conditions, 2 batches}};
\node[pipebox] (run) at (200,110) {An agent runner answers the task in one turn\\[1pt]{\itshape Codex CLI, Claude Code; two model tiers}};
\node[pipebox] (sc)  at (300,110) {Scores: evidence kept $R$, answer $A$, quality $Q$\\[1pt]{\itshape and blinded model judges}};
\node[pipebox] (rec) at (400,110) {A record of every run\\[1pt]{\itshape hashes, prompt, model, token counter}};
\draw[arr] (ctx) -- (cmp);
\draw[arr] (cmp) -- (run);
\draw[arr] (run) -- (sc);
\draw[arr] (sc) -- (rec);
\node[lab] at (0,34) {B. The four questions, and where the article answers them};
\node[rqbox] (q1) at (0,28)   {\textbf{RQ1} How many tokens does each method save, and of what?\\[1pt]{\itshape Section~\ref{sec:rq1}, Table~\ref{tab:evidence}}};
\node[rqbox] (q2) at (125,28) {\textbf{RQ2} When do the savings keep the evidence, and when do they remove it?\\[1pt]{\itshape Sections~\ref{sec:rq2}--\ref{sec:batch2}, Figures~\ref{fig:centerpiece}--\ref{fig:scatter}}};
\node[rqbox] (q3) at (250,28) {\textbf{RQ3} Do two runners, or two model tiers, answer differently from the same context?\\[1pt]{\itshape Section~\ref{sec:rq3}, Supplement S7}};
\node[rqbox] (q4) at (375,28) {\textbf{RQ4} Which records make such an experiment auditable?\\[1pt]{\itshape Section~\ref{sec:rq4}, Section~S4}};
\node[anchor=north west, text width=486pt, inner sep=0pt, font=\fontsize{8}{9.6}\selectfont\sffamily\itshape] at (0,-30) {Section~\ref{sec:methods} gives the cases, conditions, runners and metrics; Section~\ref{sec:discussion} turns the answers into guidance by workload (Table~\ref{tab:guidance}); Section~\ref{sec:threats} states the limits.};
\end{tikzpicture}

%% file: sections/02-related.tex
\section{Related work}\label{sec:related}

Four strands of prior work meet in this study: methods that shorten a prompt, the compaction that agent frameworks already do, ways of scoring what a shortened text or an answer still contains, and the norms for a benchmark that runs language models. Section S10 of the supplementary material tabulates the closest works beside this one: whether methods are compared at matched savings, whether an agent consumes the compressed material, and whether the evaluation locates the lost information per case.

\subsection{Prompt and context compression}

LLMLingua prunes prompts with a small language model \citep{jiang2023llmlingua}, LongLLMLingua extends it to long contexts \citep{jiang2024longllmlingua}, and LLMLingua-2, the learned compressor we test, replaces perplexity-based pruning with a task-agnostic token classifier \citep{pan2024llmlingua2}. Selective Context removes redundant units from long inputs \citep{li2023selective}, context-aware prompt compression scores sentence relevance for a given query \citep{klibanov2025cpc,workday2026cpc}, and retrieval-side compressors such as RECOMP select or summarize passages for a query \citep{xu2024recomp}; our selective filter is of that family. Soft compressors such as the in-context autoencoder replace the text by memory vectors \citep{ge2024icae}; a phrase-level measure cannot be computed on their output, which marks the scope of this benchmark as text-to-text compression. Where information sits in the context matters as well as whether it is present \citep{liu2024lost}; MemGPT treats memory management as a system problem \citep{packer2023memgpt}; measurements in the wild ask that latency, overhead and quality be reported together \citep{promptWild2026}; and a survey places compression inside context engineering \citep{mei2025context}.

These evaluations score what a model does with the compressed text, at fixed token budgets \citep{jiang2023llmlingua,pan2024llmlingua2}. Some also look inside it, at a coarser grain than ours: Selective Context asks a model to reconstruct the original \citep{li2023selective}, LongLLMLingua reports whether the document that holds the answer is kept \citep{jiang2024longllmlingua}, and RECOMP reports how often the gold answer span is still present in the compressed evidence \citep{xu2024recomp}, the closest prior measure to ours. None of them annotates several evidence items per case and reports, at matched savings, which of them each method dropped, with an agent tool answering from the result. Long-context benchmarks, from a needle in filler \citep{kamradt2023needle} through RULER \citep{hsieh2024ruler} to LongBench \citep{bai2024longbench}, test whether a model can find and use what its context holds with the material intact; our cases compress it first.

\subsection{Compression inside agent frameworks}

Agent frameworks compact their own histories, by rule or by model-written summary. SWE-agent collapses each observation older than the last five into a single line \citep{yang2024sweagent}; the OpenHands condenser keeps the first and last events verbatim and summarizes the middle with a model, so edge truncation is its summary-free limit \citep{openhands2026condenser}. Claude Code and Codex CLI summarize their own history once it passes a token threshold, and both also compact on request \citep{claudecode2026compaction,codex2026compaction}. On SWE-bench Verified, observation masking matched model summarization at lower cost, so a heuristic baseline is a serious contender \citep{lindenbauer2025complexitytrap}. Tool-output filters such as Headroom compress JSON results and logs before they enter the context \citep{headroom2026}, and ACON optimizes a compression guideline from the trajectories that fail with compression and succeed without it \citep{kang2025acon}. Their evaluations report task success and cost; OpenHands records which events a condensation removed, and ACON infers from a failed trajectory that something was lost, but none reports which pieces of task evidence the compacted context no longer contains, which is what the benchmark measures. Our conditions are simplified analogues of these strategies, not reimplementations (Table~\ref{tab:methods}), and no result in this article describes a named product.

\subsection{Scoring what survives and what is answered}

Retention as we define it descends from nugget evaluation: the pyramid method scores a summary against an inventory of content units \citep{nenkova2004pyramid}, TREC question answering scores an answer by the gold nuggets it contains \citep{lin2006nugget}, and nugget recall has been automated for retrieval-augmented generation \citep{pradeep2025nugget}. Those measures score the system's answer; ours scores the compressor's output before any model reads it and reports answer coverage separately. Faithfulness evaluation asks the converse question, whether a summary asserts anything its source does not support, by entailment over sentences \citep{laban2022summac} or by atomic facts \citep{min2023factscore}; the identifiers our model-written summaries added are an error of that kind, and a summary can be consistent with its source and still drop the decisive line. Scoring the agent's answer is a problem of its own: lexical matching is deterministic and cheap but credits generic wording and misses paraphrase, while language-model judges credit paraphrase and agree with human preferences about as well as humans agree with each other \citep{zheng2023judge}, yet only the largest of 13 judge models reached reasonable alignment with humans, even a lexical containment rule ranked systems usably \citep{thakur2025judging}, and a judge may favor its own model family \citep{panickssery2024selfpref}. We therefore pair a lexical rule with judges from three families, report chance-corrected agreement and test self-preference directly (Section~\ref{sec:judges}).

\subsection{Benchmark validity and provenance}

The design follows the norms of empirical software engineering: cases and controls, preserved materials, stated threats to validity, and no claim stronger than the design supports \citep{kitchenham2002guidelines,runeson2009case,wohlin2012experimentation}. Benchmark-validity checklists add requirements: BetterBench finds that most AI benchmarks report no statistical uncertainty and do not allow easy replication \citep{reuel2024betterbench}, the Agentic Benchmark Checklist documents flaws in task setup and reward design, among them the insufficient tests of SWE-bench Verified \citep{zhu2025agentic}, and agent evaluations are urged to report cost beside accuracy \citep{kapoor2025agents}; we use SWE-bench trajectories, not its tests, so the test-adequacy flaw does not transfer. Public material may have entered a model's training data \citep{sainz2023contamination}, and SWE-bench has a second leak: in a manual screen, about a third of the patches that SWE-agent and GPT-4 resolved had their solution in the issue text \citep{aleithan2024swebenchplus}, so a task can be answerable without its material; Section~\ref{sec:threats} states what both mean for our trace cases. The record a run leaves should let others rerun it, as the reproducibility checklists of the machine-learning venues require \citep{pineau2021reproducibility}, which is the purpose of the record of Section~\ref{sec:provenance}.

%% file: sections/03-methods.tex
\section{Materials and methods}\label{sec:methods}

\subsection{Study design}\label{sec:design}

The study has two batches of agent runs and three supporting arms. The two batches are analyzed together in one model (Section~\ref{sec:batch2}); the supporting arms are analyzed separately. Batch 1 is a full matrix over nine short cases, five conditions, two runners and three repetitions, 270 runs on one day (5 June 2026). The compress-only arm applies every compressing condition to all 17 cases and scores what survives, without a runner, so that the model-based compressors and the long traces can be compared with the rest at the same budget. The judge arm re-scores all 270 batch-1 answers blind to method and runner. The compaction arm tests whether the two CLIs' own in-loop compaction can be triggered and read. Batch 2 ran after the workload taxonomy and six predictions had been frozen (Section~\ref{sec:stats}): the matrix over all 17 cases, eight conditions and five repetitions under one CLI with two model tiers, 1,360 runs on 18 to 20 October 2026, scored by the lexical rule (Section~\ref{sec:batch2}); the judge panel of Section~\ref{sec:judges} scored all 1,360 answers on 25 to 27 October 2026 (Section S6).

\subsection{Cases}\label{sec:cases}

A case is a small, complete task of the kind an agent meets in a long run: diagnose a build log, inspect a permission file, triage a pull request. Table~\ref{tab:cases} lists the cases and says where the decisive evidence sits, because that decides whether a compressor keeps it: in the middle of the context, in nested record fields, or spread through prose without any marker, each the blind spot of one kind of method. Six short cases are fixtures we wrote; three are frozen excerpts from an AI incident feed, the Open Contracting Partnership data registry and the Code Review Open Platform \citep{aiStatus2026,crop2026,ocp2026registry}. The nine short cases carry 63 evidence phrases and the eight traces 32; sizes and gold counts are in Section S8 of the supplementary material.

\begin{table*}[t]
\caption{The 17 cases, and where the decisive evidence sits in each. Cases \casecode{C1}--\casecode{C9} are short (211 to 4,262 tokens on the counter of Section~\ref{sec:metrics}); \casecode{T1}--\casecode{T8} are long records of a coding agent at work (22,012 to 44,642 tokens on the same counter; the cut of Section~\ref{sec:cases} is in \texttt{cl100k\_base} tokens).\label{tab:cases}}
\footnotesize
\begin{tabularx}{\textwidth}{@{}L{0.04\textwidth}L{0.22\textwidth}L{0.18\textwidth}Y@{}}
\toprule
Case & Task & Material & Where the decisive evidence sits \\
\midrule
\casecode{C1} & Diagnose a build log & Authored log & In a block of six lines in the middle of the log; a secondary failure near the end \\
\casecode{C2} & Inspect MCP server permissions & Authored JSON & Inside nested permission values of server records; some fields state what is missing \\
\casecode{C3} & Summarize attestation evidence & Authored notes & In relations between concepts spread across the notes, with no markers \\
\casecode{C4} & Triage a pull request & Authored thread & In one continuous-integration line in the middle, among stale labels and review noise \\
\casecode{C5} & Find a code bug & Authored code and test output & In one faulty line among filler functions \\
\casecode{C6} & Review a procurement anomaly & Authored CSV table & In one decisive row among similar rows, with false leads \\
\casecode{C7} & Read an incident feed & Public excerpt, NDJSON & In comparisons across records; one record has a negative duration \\
\casecode{C8} & Read a procurement registry & Public excerpt, notes & In formats, cadence, license and caveats, with no markers \\
\casecode{C9} & Assess a code review dataset & Public excerpt, notes & In scale, privacy and licensing facts, with no markers \\
\midrule
\casecode{T1}--\casecode{T8} & Explain what a coding agent fixed & Eight public trajectories of a coding agent on SWE-bench Verified & In the files the fix touched (9 phrases over 8 traces), one test that must pass (8), the first error line (8) and a removed code line (7); file names recur, the error line occurs once in four traces, and the removed line recurs but carries no marker \\
\botrule
\end{tabularx}
\begin{tablenotes}
\item MCP: Model Context Protocol. NDJSON: newline-delimited JSON. The trace cases are the SWE-bench Verified instances django-11149, django-14752, django-16901, requests-1921, xarray-3993, sphinx-8035, sphinx-8621 and sympy-15875; their gold sets are derived by rule.
\end{tablenotes}
\end{table*}

The eight trace cases answer the concern that authored fixtures are too clean: we wrote none of their content and chose none of their gold phrases. They are public trajectories of SWE-agent on SWE-bench Verified instances, released under an open license \citep{complexitytrap2025data,lindenbauer2025complexitytrap,jimenez2024swebench}; the context of a case is the sequence of tool observations the agent received, cut at 40,000 \texttt{cl100k\_base} tokens. A rule derives the gold set in four categories: the files the reference patch changes, the visible form of one test that must pass after the fix, the first error line in the trace, and a line that the reference patch removes. Every gold phrase occurs verbatim in the context, so full-context retention is 1 by construction. Section S1 gives the source, the eligibility rule, the draw and the derivation of each gold set.

Each case consists of a context fixture, a task statement, a keyword list and a gold file. We wrote the keyword lists of the nine short cases with the task statements and the gold files, before any run; for the trace cases a rule derives the list from the gold set. The keyword list is visible to the rule-based filters and to the keyword-aware summary of batch 2, so these conditions are informed filters, and their retention is an upper bound for filters of their kind rather than the retention of a deployable one; Section S9 reruns both filters with keywords taken from the task statement alone and against random lines at the same budget. The gold file is visible to no compressor and no runner. It holds the evidence phrases, quoted verbatim from the fixture, and the answer elements, short statements the answer must contain.

\subsection{Conditions}\label{sec:conditions}

Table~\ref{tab:methods} lists the conditions in plain words, with the deployed strategy each one is a simplified analogue of; the selection rules and budgets as implemented appear in Section S8. Full context is the control. Edge truncation keeps the beginning and the end, as the first-and-last-events condensers of deployed agents do; it is the positional baseline and doubles as a mechanism check, because it must fail exactly when the decisive evidence lies in the omitted middle. The keyword filter, the selective filter and structured preservation are deterministic rule-based methods of our own; the selective filter approximates Selective Context \citep{li2023selective} and is not a faithful reproduction. LLMLingua-2 \citep{pan2024llmlingua2} and the two LLM summaries are model-based and held to the size of the edge-truncation output on the same case. The budget is $\lfloor 0.35T\rfloor$ tokens on the counter of Section~\ref{sec:metrics}, at least 64 and at most 1,200; the cap binds only on the traces, where it binds for every method, so the main trace analysis lifts it (the proportional budget) and reports the capped budget as a stress condition. The savings are matched on average and not per case: every compressing condition removed 62 to 73 percent of the short cases on average, with a wider spread per case (Table~\ref{tab:evidence}, Section~\ref{sec:rq1}).

\begin{table*}[t]
\caption{The conditions in plain words, and the deployed strategy each one is a simplified analogue of. The selection rules, budgets and model identifiers as implemented appear in Section S8. No result in this article describes a named product.\label{tab:methods}}
\footnotesize
\begin{tabularx}{\textwidth}{@{}L{0.17\textwidth}YL{0.30\textwidth}@{}}
\toprule
Condition & What it keeps & Simplified analogue of \\
\midrule
\methodname{Full context} & Everything; the control. & No compression \\
\methodname{Edge truncation} & The beginning and the end, with a marker that says how much was cut from the middle. & The first-and-last-events rule of summarizing condensers, without the summary \\
\methodname{Keyword filter} & Lines that carry the case keywords, error and risk markers, or words about causes and fixes, in source order; always the first and last lines. & Tool-output filters that keep error lines and identifiers \\
\methodname{Selective filter} & Sentences and lines ranked by how much distinct content, how many keywords and identifiers they carry; the best until the budget is full. & Prompt-compression libraries; approximates Selective Context \\
\methodname{Structured preservation} & Whole JSON records that carry risk markers (write or delete capability, admin, credentials, missing audit logging); on non-JSON input, the keyword filter. & JSON tool-output filters such as Headroom \\
\methodname{LLMLingua-2} & The tokens a trained classifier ranks most informative, cut to the size of the edge-truncation output. & Learned prompt compressors \\
\methodname{LLM summary} & A summary written by one fixed model under one fixed prompt that asks for concrete evidence verbatim; it sees neither the task nor the keywords. & Summarizing condensers; ACON \citep{kang2025acon} \\
\methodname{LLM summary, keyword-aware} & As the LLM summary, with the case keyword list and the instruction to keep the sentences that carry those keywords; batch 2 only. & Query-aware summarizing condensers \\
\methodname{Native compaction} & Whatever the CLI's own compaction keeps when the material is delivered over several turns and the window fills. & Claude Code and Codex CLI compaction \\
\botrule
\end{tabularx}
\begin{tablenotes}
\item The keyword, selective and structured conditions are our own implementations and read the case keyword list, so they are informed filters (Section~\ref{sec:cases}).
\end{tablenotes}
\end{table*}

Batch 2 adds the keyword-aware summary: the same model, budget and prompt, plus the keyword list that the rule-based filters receive and the instruction to keep the sentences that carry those keywords. It receives no task statement, because a summarizer that sees the task answers it instead of compressing, and it closes the information gap of batch 1, where the model-based conditions saw neither task nor keywords while the filters saw the keywords.

The compaction arm delivered the build-log case \casecode{C1} in eight parts, with the original log as part 4 and filler without gold vocabulary in the other parts, to Claude Code and Codex CLI under automatic and manual compaction, and recorded the trigger, the token counts, the summary where the CLI exposes it, the gold phrases it kept and the model's own statement of what it lost (Section S5). The batch-2 compaction arm ran the pinned batch-2 CLI, Claude Code 2.1.292 with \texttt{claude-sonnet-5-5}, on all 17 cases on 27 October 2026. It delivers one part per turn through a gated tool, and one no-compaction control run per case calibrated a threshold so that compaction falls after part 6, two parts past the decisive part. Where both margins around that threshold reached 1,500 tokens, in 11 cases, the arm used the CLI's automatic compaction; in the other 6, all traces, it sent \texttt{/compact} after the same part. Five runs per case, 85 in all, compacted at the planned part. Each run records the summary, the gold phrases it kept and the model's own statement of what it lost, and the 85 answers and 17 control answers went to the two judges of the panel that are not from the arm's provider, with \texttt{step-5-preview} as the third (Section S6).

\subsection{Runners}\label{sec:runners}

Two agent command-line tools answered in batch 1: Codex CLI 0.130.0 with \texttt{gpt-5.4-mini}, and Claude Code 2.1.158 with \texttt{claude-sonnet-4-6}, requested as the alias \texttt{sonnet} and read from the usage block of each result; tables use the short names Codex and Claude. Claude Code ran with its tools disabled and Codex CLI executed no tool command in any run, so every answer came from the prompt alone. Both received the same prompt: the task, the expected output, the compressed context in a fenced block, and four required parts (findings, evidence used, any missing evidence caused by compression, one sentence on governance relevance). The prompt named the method identifier, which lets a runner condition its caveats on the label (Section~\ref{sec:threats}), and required exact preservation of identifiers, quoted values and evidence phrases. The compressors are deterministic or frozen (Section~\ref{sec:provenance}), so repetitions sample the variability of the runner's answer only.

Batch 2 ran one CLI, Claude Code 2.1.292, in two arms that differ only in the model tier, \texttt{claude-sonnet-5-5} and \texttt{claude-haiku-4-5-20251001}, each pinned by name and recorded from the provider's response in every run; tables use the short names Sonnet and Haiku. The Haiku arm used extended thinking in every run and the Sonnet arm in none, which Section~\ref{sec:rq3} takes into account. Codex CLI was not repeated: no Codex account was available to the study for batch 2, and its compaction summary is server-encrypted, so a compaction arm would leave no summary that can be checked. Batch 2 also ran with tools disabled, and the same prompt, byte for byte, keeps the two batches comparable.

\subsection{Metrics}\label{sec:metrics}

Four numbers describe a run: how much was removed, how much of the evidence survived, how much of the answer is there, and a quality score that combines the last two. For a case with original context $C$, compressed context $C'$ (including the method's header or omission marker), final answer $y$, evidence phrases $G_e$ and answer elements $G_a$, savings is
\begin{equation}
S = 1 - T(C')/T(C),
\end{equation}
where $T(\cdot)$ counts the matches of the regular expression \verb!\w+|[^\w\s]!, runs of word characters and single punctuation characters. Savings is distinct from the runner's token accounting, which includes the scaffold, cached input, reasoning and output; we report both. Retention is the share of evidence phrases that survive verbatim,
\begin{equation}
R = \lvert\{g \in G_e : \mathrm{fold}(g) \sqsubseteq \mathrm{fold}(C')\}\rvert \,/\, \lvert G_e \rvert,
\end{equation}
where fold is case folding and $\sqsubseteq$ is substring containment, with no further normalization. For a phrase or element $x$, let $\mathrm{tok}(x)$ be the tokens of $\mathrm{fold}(x)$ matching \verb![a-z0-9_./:-]+! with more than two characters, and let $\mathrm{cov}(x, z)$ be the share of them that occur as substrings of $\mathrm{fold}(z)$. Answer coverage is
\begin{equation}
A = \lvert\{a \in G_a : \mathrm{cov}(a, y) \ge 0.55\}\rvert \,/\, \lvert G_a \rvert,
\end{equation}
and quality is
\begin{equation}
Q = (R + A)/2.
\end{equation}
$R$ is a property of the compressed context and $A$ of the answer, and the two are reported separately throughout; $Q$ summarizes them where one number per method is needed, and weighting them equally keeps a method that retains the evidence but leads to a wrong answer, or the reverse, from scoring as perfect. LLMLingua-2 and the LLM summaries drop or rewrite tokens inside phrases, so verbatim containment undercounts what they keep; for the compress-only arm we also report fuzzy retention $R_f$, which credits a phrase $g$ when $\mathrm{cov}(g, C') \ge 0.55$ and so adds no parameter. The threshold 0.55 is a free parameter of both $A$ and $R_f$; Section~\ref{sec:validity} sweeps it from 0.35 to 0.85.

A worked example shows why the two parts are scored apart. In the build-log case the six evidence phrases sit on six adjacent lines in the middle of the log, and edge truncation lost all of them. The answer said that the root cause and the failing file were not visible, yet the lexical rule credited one answer element, because three generic words of it, ``first'', ``failing'' and ``file'', occur in the answer. The run scored $Q = 0.125$, against a perfect score under every other condition on that case (Section S8). Whether an answer names the missing evidence, as the prompt asks, is reported as a diagnostic outside $Q$, because a score that rewarded the requested wording would credit nearly every compressed run. Generic credit of this kind is the reason the answers were also judged.

\subsection{Blinded evaluation of the answers}\label{sec:judges}

Every batch-1 answer was scored again by language-model judges, blind to the method, the runner and the repetition. The rubric awards each answer element 2 points when the answer states it explicitly and correctly, 1 when it is partial or non-specific and 0 when it is absent, wrong or declared undeterminable; the judge answer score is the mean element score divided by two, and the judge quality is $(R + A_{\mathrm{judge}})/2$ (Section S2). Two judges from different providers, \texttt{gpt-oss-20b} and \texttt{nemotron-3-super-120b-a12b}, scored all 270 answers; the second is also the model behind the LLM summary, which gave no batch-1 answer, and is replaced for batch 2. A third, \texttt{claude-haiku-4-5-20251001}, from the Claude runner's provider, scored an 80-answer calibration subset that covers every case, every method and both runners. We report the judges' agreement with each other and with the lexical score (Krippendorff's $\alpha$ \citep{hayes2007krippendorff}, weighted $\kappa$, Spearman's $\rho$ and Bland--Altman limits \citep{bland1986agreement}), and a self-preference index: a judge's deviation from the other judges on answers from its own provider's runner, minus its deviation on the other answers. A fourth judge, \texttt{step-5-preview}, from a fourth provider that runs no arm of the study, scored the same 80 answers. The fourth judge agreed with each of the other three at linear $\kappa$ 0.84 to 0.89, and the four together reach $\alpha$ 0.899 (Section S11). Two human raters, neither of them an author, then reviewed the panel's verdicts on a sample of 80 answers with 327 elements, drawn from all 17 cases and every condition of both batches. For each element the form showed the task, the answer, the gold element and the panel's verdict (\emph{stated} when at least two of the three judges gave 2 points), and the rater confirmed or overturned it; the form did not show the method, the batch, the model or the retention. The sample, the analysis and the decision rule (confirmed if each rater overturns at most 10 percent) were fixed before any rating; one rater rated the sample twice, a departure from the protocol that Section S13 reports.

\subsection{Statistical analysis}\label{sec:stats}

The case is the unit of analysis, because cases, not repetitions, are where methods differ: for each case and method we average over runners and repetitions. Every mean carries a 95 percent percentile bootstrap interval over cases (10,000 resamples, fixed seed); paired contrasts use per-case differences with the mean difference as the effect size, rank-based effect sizes, and an exact two-sided Wilcoxon signed-rank test under Holm adjustment \citep{holm1979}; linear mixed-effects models of $Q$ estimate the method and runner effects, one with a random intercept for case and one that adds a random effect for each method within a case. With nine cases the smallest attainable two-sided $p$ is 0.004, or 0.039 after adjustment, a floor that zero differences raise further. Retention is fixed per cell and compared at the case level only. $Q$ is bounded and sits at its ceiling for many cells, so beside the linear models we fit a binomial generalized estimating equation to the credited answer elements, with the case as the cluster. The article's thesis, that a phrase which survives compression is what lets the runner state the element it supports, is tested by correlation and mixed models of the judged answer score on $R$, by a cross-tabulation of each element's credit against the survival of its identifier, and by rerunning the lexical rule under 24 variants (Section~\ref{sec:validity}). Both batches enter one linear mixed model of $Q$ over all 1,630 runs, with the method, estimated separately for the short cases and the traces, and the answering configuration (the four combinations of CLI version and model in Section~\ref{sec:runners}) as fixed effects and random intercepts for case and for method within case; because no configuration ran in both batches, the configuration term absorbs every difference between the batches, and a likelihood-ratio test on the shared cases and conditions checks whether the configurations change the method effects (Section~\ref{sec:batch2}). Section S3 states every procedure and gives the full tables.

We group cases by the form of their decisive evidence: structured records (\casecode{C2}, \casecode{C6}), marked logs, threads and code (\casecode{C1}, \casecode{C4}, \casecode{C5}), and dispersed facts (\casecode{C3}, \casecode{C7}--\casecode{C9}). The grouping was derived after batch 1, so for batch-1 data it is descriptive. Before any batch-2 run, on 12 October 2026, we froze it in a dated note with a mechanical assignment rule for new cases, six directional predictions, their decision rules and sensitivity analyses; the note and its SHA-256 are in the data packet, and its rule, predictions and decision rules are reproduced in Section S6. All three public excerpts are dispersed facts, so in batch 1 that group is confounded with case origin. Section S12.3 reports every prediction under the frozen decision rules, and where the frozen text admits two readings, under both.

\subsection{Provenance and release}\label{sec:provenance}

Every run leaves one record. The record identifies the cell, hashes every input and output file with SHA-256, and holds the measurements and the scores with the lists of missing phrases and elements (Section S4); each run directory also holds the prompt, the compressed context, the final answer, the runner's raw output and its error log. Before release a sanitizer replaces local paths, host addresses, user names and project names, and any raw log that still carries account details is withheld. The endpoint behind the LLM summaries is not byte-deterministic at temperature 0 (recomputed for batch 2, 4 of 16 outputs matched the earlier bytes), so batch 2 freezes each cell's compressed context once, with its SHA-256 in the batch manifest, and both arms read the same bytes; the runs are re-scorable from those bytes, the summaries not reproducible bit for bit. The batch-2 harness reproduced the batch-1 compressed texts of every deterministic cell byte for byte (45 of 45 by SHA-256) and refuses a batch whose CLI version or model identifier changes between runs.

%% file: sections/04-results.tex
\section{Results}\label{sec:results}

\begin{figure*}[t]
\centering
\includegraphics[width=0.9\textwidth]{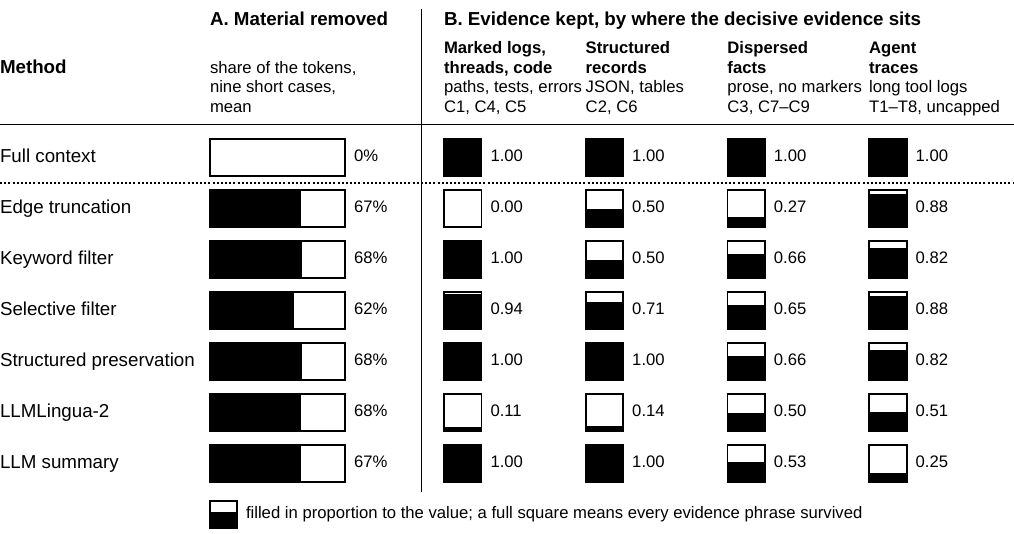}
\caption{Same savings, different evidence kept. (A) The share of the material each method removed, averaged over the nine short cases (Section~\ref{sec:rq1}). (B) The share of the gold evidence phrases that survived compression, compress-only, averaged over the cases of each group: 3 cases with marked logs, threads and code (18 phrases), 2 with structured records (14), 4 with facts dispersed through prose (31), and the 8 agent traces (32) under the proportional budget; a square is filled in proportion to the value.\label{fig:centerpiece}}
\end{figure*}

All 270 batch-1 runs and all 1,360 batch-2 runs completed, and we analyze them together. Three findings carry the article. First, at the same savings the share of evidence kept ran from none to all of it, so savings say nothing about what was lost (Figure~\ref{fig:centerpiece}). Second, which method kept the evidence depended on where the evidence sat; on the material both batches share, the order of the methods held under all four answering configurations and under both scorers (Table~\ref{tab:evidence}; Table S26). Third, the model-based compressors lost the most evidence on agent traces, and the model-written summary also added names the traces never contained. Each subsection below opens with its finding; Section S12 of the supplementary material gives the detailed numbers in the same order, and Section S11 the measurements behind every statement.

\begin{table*}[t]
\caption{What each method removed, what it kept, and what that cost the answer, from one analysis of all 1,630 runs. Removed: mean share of the material removed on the nine short cases, in percent, with the lowest and highest case. $R$: share of the gold evidence phrases kept verbatim, compress-only, by group: marked logs, threads and code (3 cases; 18 phrases), structured records (2; 14), dispersed facts (4; 31), and the eight traces (32) under the proportional budget. $\Delta Q$: difference in quality $(R + A)/2$ from full context, estimated separately for the nine short cases and the eight traces by one mixed model over both batches, with the answering configuration as a fixed effect and random intercepts for case and for method within case (Sections~\ref{sec:stats} and~\ref{sec:batch2}); in brackets the 95 percent bootstrap interval of the per-case difference over cases. Judge: the same with the judges' answer score in place of the lexical one. Full context scored $Q$ 0.986 on the short cases and 0.934 on the traces in batch 2 (Section S12).\label{tab:evidence}}
\scriptsize
\setlength{\tabcolsep}{2pt}
\begin{tabular*}{\textwidth}{@{\extracolsep{\fill}}llllllllll@{}}
\toprule
 & & \multicolumn{4}{l}{$R$, compress-only} & \multicolumn{2}{l}{$\Delta Q$ against full context} & \multicolumn{2}{l}{$\Delta Q$, judge} \\
\cmidrule(lr){3-6}\cmidrule(lr){7-8}\cmidrule(lr){9-10}
Method & Removed & Marked & Struct. & Disp. & Traces & 9 short cases & 8 traces & Short & Traces \\
\midrule
Full context & 0 & 1.000 & 1.000 & 1.000 & 1.000 & -- & -- & -- & -- \\
Edge truncation & 67 [63, 72] & 0.000 & 0.500 & 0.270 & 0.875 & $-$0.618 [$-$0.778, $-$0.428] & $-$0.058 [$-$0.128, 0.002] & $-$0.753 & $-$0.059 \\
Keyword filter & 68 [54, 92] & 1.000 & 0.500 & 0.658 & 0.819 & $-$0.245 [$-$0.435, $-$0.085] & $-$0.089 [$-$0.127, $-$0.047] & $-$0.301 & $-$0.102 \\
Selective filter & 62 [53, 71] & 0.944 & 0.714 & 0.649 & 0.875 & $-$0.198 [$-$0.328, $-$0.085] & $-$0.058 [$-$0.102, $-$0.012] & $-$0.234 & $-$0.070 \\
Structured preservation & 68 [54, 92] & 1.000 & 1.000 & 0.658 & 0.819 & $-$0.158 [$-$0.275, $-$0.051] & $-$0.097 [$-$0.144, $-$0.047] & $-$0.200 & $-$0.104 \\
LLMLingua-2 & 68 [64, 73] & 0.111 & 0.143 & 0.497 & 0.508 & $-$0.444 [$-$0.532, $-$0.369] & $-$0.235 [$-$0.285, $-$0.187] & $-$0.471 & $-$0.271 \\
LLM summary & 67 [64, 72] & 1.000 & 1.000 & 0.531 & 0.250 & $-$0.188 [$-$0.326, $-$0.072] & $-$0.431 [$-$0.498, $-$0.350] & $-$0.201 & $-$0.555 \\
LLM summary, keyword-aware & 73 [63, 89] & 1.000 & 1.000 & 0.638 & -- & $-$0.153 [$-$0.275, $-$0.049] & $-$0.443 [$-$0.519, $-$0.348] & $-$0.194 & $-$0.546 \\
\botrule
\end{tabular*}
\begin{tablenotes}
\item Group values are means of case values. Structured preservation falls back to the keyword filter on input that is not JSON, so the two coincide on eight of the nine short cases and on every trace. The model-based conditions and the traces ran in batch 2 only; the five other conditions on the short cases rest on the 720 runs both batches share. $R$ of the summaries is the compress-only draw of a non-deterministic endpoint; the batch-2 runners saw their own frozen draw per cell (Section~\ref{sec:provenance}), which kept 0.198 (summary) and 0.171 (keyword-aware summary) of the trace phrases; the keyword-aware summary was not run compress-only on the traces. Under the fixed cap of 1,200 tokens no method kept half of the trace phrases (best 0.475, selective filter). Section S12 gives $Q$ per batch and per configuration.
\end{tablenotes}
\end{table*}

\subsection{RQ1: Savings and the runner's token accounting}\label{sec:rq1}

\textit{A savings figure means little until it names its denominator.} Every compressing method removed about two thirds of the short-case material on average (Table~\ref{tab:evidence}), but what that saved in the request depended on the tool. In batch 1 the case material was a small part of what each CLI sent, so removing two thirds of it cut the provider-reported input by about a tenth; the later CLI version of batch 2 sent far less of its own context, and the same compression cut the reported input by about half on the short cases and by half to four fifths on the traces. A savings figure must therefore state whether it counts the material, the prompt or the whole request.

\subsection{RQ2: When savings keep the evidence}\label{sec:rq2}

\begin{figure*}[t]
\centering
\includegraphics[width=0.9\textwidth]{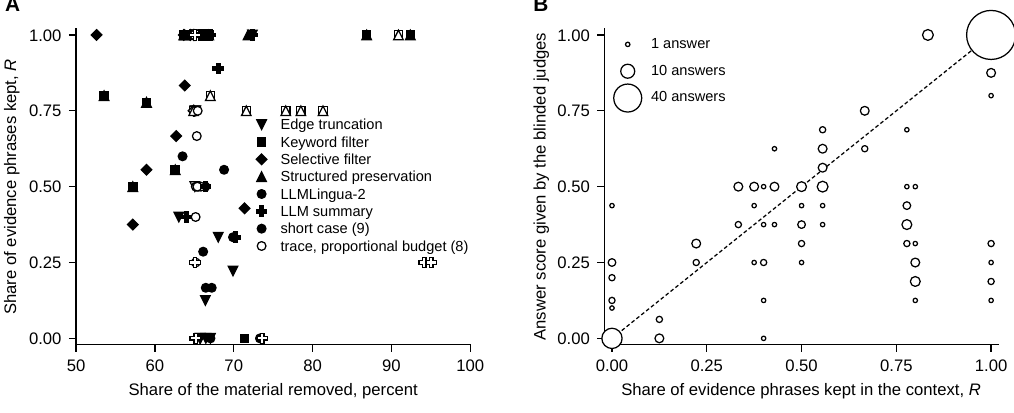}
\caption{Savings do not predict retention, and retention predicts the answer. (A) Every compress-only cell of the 17 cases and 6 compressing methods: material removed against evidence phrases kept verbatim; filled markers are the 9 short cases, open markers the 8 traces under the proportional budget; methods with identical output on a case coincide. (B) Every batch-1 answer (270): the retention of its compressed context against the answer score of the two blinded judges; circle area is proportional to the number of answers at a point, and the dashed line is the diagonal. Spearman's $\rho = 0.87$; the 30 answers given from a context that kept no evidence phrase scored 0.07 on average and never above 0.44, and 123 of the 138 given from a context that kept every phrase received full credit from the judges.\label{fig:scatter}}
\end{figure*}

\textit{High savings kept the evidence when the method's selection rule matched the form of the evidence, and removed it when the decisive item sat where the rule does not look.} At a matched budget savings did not predict retention: across the 102 compress-only cells (the 17 cases under the six methods run compress-only on every case) the rank correlation between the two is nil (Spearman's $\rho = -0.11$; Figure~\ref{fig:scatter}A).

Grouping the cases by where their decisive evidence sits shows the pattern (Figure~\ref{fig:centerpiece}B). Where the evidence carries explicit markers, the keyword filter and structured preservation kept all of it and scored a perfect quality, while edge truncation, which cuts exactly the marked middle, scored about a fifth. Where the evidence sits in nested records, structured preservation kept the flagged records whole and the keyword filter kept field names without their values. Where the evidence is dispersed through prose without markers, no compressor kept more than about two thirds, and the judges scored those answers at half or less. Full context was not a guarantee either: the runner itself missed elements in some full-context runs, and the quality score counts that loss.

The agent traces reverse the picture for edge truncation. In a trajectory the same file names and test identifiers recur, so they reach the head and tail windows, and edge truncation kept seven of every eight evidence phrases under the proportional budget. The model-based compressors failed here. LLMLingua-2 deletes tokens inside phrases and kept about half of them verbatim. The LLM summary kept a quarter, and its summaries name identifiers that occur in neither the trace nor the task: 137 of the 870 distinct identifier-like tokens in the eight summaries, among them a constant, \texttt{MIN\_NUM\_FORMS}, that the trace of \casecode{T1} never contains. The summaries of the nine short cases added no such identifier.

\subsection{Both batches in one analysis}\label{sec:batch2}

\textit{On the material both batches share, the second batch reproduced the first under every answering configuration; where the two batches look different, the difference comes from the eight traces that only batch 2 contains.} The batches differ in more than the date: batch 1 ran Codex CLI 0.130.0 with \texttt{gpt-5.4-mini} and Claude Code 2.1.158 with \texttt{claude-sonnet-4-6} on nine short cases and five conditions; batch 2 ran Claude Code 2.1.292 with \texttt{claude-sonnet-5-5} and with \texttt{claude-haiku-4-5-20251001}, the latter with extended thinking, on all 17 cases and eight conditions (Section~\ref{sec:runners}). No configuration ran in both batches, so batch and configuration cannot be told apart. What the batches share is decisive for a joint analysis: the prompt, the scoring rule and the 45 compressed contexts of the five common conditions on the nine short cases, which are byte-identical across batches, so on that overlap any difference between configurations comes from the answering side.

We therefore fit one mixed model to all 1,630 runs, with method effects estimated separately for the nine short cases and the eight traces, the answering configuration as a fixed effect, and random intercepts for case and for method within case (Section~\ref{sec:stats}). On the shared runs, changing the tool and model shifted the overall quality by at most 0.06 and the quality of any one method by 0.01 to 0.10; changing the method moved it by 0.16 to 0.62. All four configurations ordered the five common methods identically, under the lexical and the judge scores (Table S26). The configuration does interact with the method, in that the smaller batch-2 model lost more under compression than the larger one, but no cell departs from the additive model by more than 0.024. For the judge score the configuration term also absorbs the change of judge panel between the batches (Section~\ref{sec:judges}).

What differs between the batch-1 and the batch-2 tables is the case set (Table~\ref{tab:evidence}). On the nine short cases every compressor trailed full context, edge truncation by 0.62 and the LLM summary by 0.19. On the eight traces the order inverts: edge truncation trailed by 0.06, an interval that reaches zero, and the LLM summary by 0.43. The three rule-based filters cannot be told apart on either set.

Of the six predictions frozen before batch 2 (Section~\ref{sec:stats}), one held as written, two held for answer quality but not for retention, one was inconclusive and two did not hold; one of the two, P4 on the gap between the model tiers, failed under the model its decision rule names and would be undecided under a simpler one (Section~\ref{sec:rq3}). Section S6 states the predictions, and Section S12.3 reports each one under both readings of the frozen text.

\subsection{RQ3: Runners and model tiers}\label{sec:rq3}

\textit{Which tool or model answered moved the scores by up to a tenth and, on the material both batches share, never changed the order of the methods.} In batch 1 the two runners saw byte-identical compressed contexts and scored within 0.033 of each other for every method under both scorers. In batch 2 the larger model scored higher under every method, by 0.04 to 0.08 depending on the method and by 0.061 overall, less than the cost of any compressor on the short cases; the interval of the overall gap depends on the model, [0.055, 0.067] with random intercepts for case and for method within case and [0.040, 0.082] with a case intercept only (Section S12.3). The record adds a caveat the scores alone would hide: the smaller model used extended thinking in every one of its runs and the larger in none, under the CLI's defaults, so the tier contrast compares two default configurations, not two sets of weights (Section~\ref{sec:threats}).

\subsection{RQ4: What made the experiment auditable}\label{sec:rq4}

\textit{Per-run records made every batch-1 answer rescorable and exposed four gaps, each of which changed a reported result or would have made it unverifiable.} Because every batch-1 run kept its prompt, compressed context, answer and hashes, we could rescore all 270 answers and have them judged blind. The same records showed that the token counter had not been recorded, that the Codex model identity rested on the command line, that the scoring rule's acknowledgment term matched the prompt's own wording in 131 of 132 runs, and that a spot audit described as manual had been generated by a script. The batch-2 harness closes each gap (Section S4); it reproduced the batch-1 compressed texts byte for byte and recorded the model identifier from the provider's response and the reasoning tokens of every run, which is how the thinking-token difference between the two tiers came to light.

An auditable compression experiment therefore needs, per run, the hashes of the original and compressed context, the exact prompt, the raw runner output and the final answer, the CLI version, the token counter, the scoring rule, the model identifier as the provider returns it, including auxiliary models, and the reasoning tokens used.

\subsection{Validity of the lexical score}\label{sec:validity}

\textit{The blind judges ranked the methods as the lexical rule did, scored the answers lower, and placed the rule's over-credit where evidence had been lost; human raters who reviewed a sample of their verdicts overturned few.} The two judges that scored every batch-1 answer agreed closely with each other (Krippendorff's $\alpha$ 0.921), and the three batch-2 judges less closely (0.814; Section S6). The judge answer score followed the lexical score (Spearman's $\rho$ 0.843 in batch 1) but ran lower, most under edge truncation, where the lexical rule credited generic words such as ``first'' and ``file'' for elements whose identifier was absent from the answer. The method order is the same under both scorers, except that the two summaries swap places on the traces (Table~\ref{tab:evidence}), and it does not depend on the lexical rule's threshold: across 24 variants of the rule, full context ranked first and edge truncation last in every one. The two raters who reviewed the panel's verdicts on 80 answers overturned 9 of 327 each (2.8 percent), and 15 of the 18 overturns gave credit that the shown verdict had withheld. The raters gave no partial credit, so their answer score ran 0.02 above the judges' full-credit score and 0.03 below the judges' answer score, which gives half credit for a partial element. Where the lexical rule and the judges disagreed, the raters kept the judges' verdict: they credited 1 of the 44 elements the rule credited and no judge did, and all 9 that every judge credited and the rule missed (Section S13). The raters saw the verdict they reviewed, so the share they overturned is likely lower than an independent human rating would give (Section~\ref{sec:threats}).

The judges also test the article's thesis, that a phrase which survives compression is what lets the runner state the element it supports. Over the 270 batch-1 runs the judged answer score rises with $R$ (Spearman's $\rho$ 0.871 [0.662, 0.960], cases as bootstrap clusters; Figure~\ref{fig:scatter}B), and the association holds with the method held fixed. Where a gold answer element carries an identifier, the judges credited 0.929 of the elements whose identifier survived compression and 0.014 of those whose identifier was removed.

\subsection{Native compaction}\label{sec:compaction}

\textit{An agent's own compaction can be measured in the same terms as input compression only where the tool exposes its summary; where it does, automatic compaction kept about as much evidence as the best filters.} Claude Code compacted headlessly and its summary could be read back from the session log, while Codex CLI stored its summary only in encrypted form (Section S5). Over all 17 cases, the summaries of 85 compaction runs kept about four fifths of the gold phrases verbatim (0.78), and the answers after compaction were almost as complete as the 17 answers without it (0.94 against 0.99 of the answer elements). Automatic compaction kept more than the manual command (0.83 against 0.68 of the phrases verbatim), and reached $Q$ 0.88 against 0.82; the two modes cover different cases, so these values are not directly comparable with Table~\ref{tab:evidence}. Three judges, none from the provider of the compacting model, scored the same 102 answers blind to mode and placed the loss where the lexical score placed it, in what the summary kept (Section S12.7). The model's own statement of what it had lost matched the measured loss in only 35 of the 85 runs.

%% file: sections/05-discussion.tex
\section{Discussion}\label{sec:discussion}

\subsection{Choosing a compressor for a workload}\label{sec:guidance}

No compressor was best in general. Which method kept the evidence depended on where it sat and what marked it, and at a matched budget savings did not predict retention: every compressing method removed about two thirds of the short material, while the share of evidence it kept ranged from none to all of it, and the methods differed far more between cases than between repetitions. A benchmark that reports one savings figure and one quality average per method therefore hides the one result a practitioner needs, which is how the method behaves on material like theirs. Table~\ref{tab:guidance} turns the results into guidance by workload and says, for each line, how much evidence stands behind it; two of the six lines rest on two or three authored cases and should be read as hypotheses that both batches happen to agree with, not as tested rules. What holds more widely is narrower and firmer: full context ranked first on both case sets; on the nine short cases the four answering configurations ordered the methods identically, and the order changes on the traces; on the four dispersed-facts cases no compressor kept more than about two thirds of the facts on average.

\begin{table*}[t]
\caption{Practitioner guidance derived from the results, with the evidence behind each line and its strength. ``Both batches'' means the finding appeared in batch 1 and recurred in batch 2, which ran after the taxonomy had been frozen (Section~\ref{sec:stats}); the compressed contexts of the short cases are the same in both, so the second batch replicates the answers, not the compression. ``Hypothesis'' marks a line that rests on two or three authored cases.\label{tab:guidance}}
\footnotesize
\begin{tabularx}{\textwidth}{@{}L{0.17\textwidth}YL{0.27\textwidth}L{0.14\textwidth}@{}}
\toprule
Workload & Recommendation & Evidence in this article & Strength \\
\midrule
Logs, review threads and code with explicit markers & Keep lines with paths, test identifiers, error tokens and the workload's keywords; add a rule for the decisive code line, which carries no marker. Truncate by position only where identifiers recur, as in agent traces. & Three authored cases: the keyword filter kept every phrase and edge truncation none, in both batches; on the eight traces edge truncation kept slightly more, so the frozen prediction was inconclusive & Hypothesis: both batches, 3 authored cases; traces point the other way \\
Structured records (JSON, tables) with nested values & Keep a flagged record whole. A keyword filter keeps field names without their values. & JSON case: structured preservation near perfect, the keyword filter near zero in batch 1; in batch 2 the gap held on quality in both cases & Hypothesis: both batches, 2 cases \\
Facts dispersed in prose without markers & Do not compress without checking the output against the task. No method we tested kept more than about two thirds of such facts. & Four cases: the judges put the batch-1 rule-based answers at half or less; in batch 2 full context beat every rule-based condition by at least 0.15 on each case, as predicted & Both batches, 4 cases \\
Coding-agent trajectories & Set the budget as a share of the trace; avoid a fixed token cap. Recurring identifiers survive positional truncation; the first error line and removed code lines may not. & Eight traces: under a proportional budget edge truncation kept seven phrases in eight, with and without a runner; under a cap of 1,200 tokens no method kept half & Compress-only and batch 2, 8 traces from one source \\
Identifier-heavy evidence and model-based compressors & Do not prune tokens where identifiers must survive verbatim. Check a model-written summary for content absent from the source before an agent acts on it. & 17 cases: LLMLingua-2 kept under two fifths of the phrases verbatim, the summaries about half; on the traces the summary kept a quarter (compress-only draw) or a fifth (the batch-2 draw) and added identifiers the source never contained (Section~\ref{sec:rq2}) & Compress-only and batch 2, 17 cases \\
Reporting savings & State the denominator, and report retention, answer quality, runner identity and model version with every savings figure. & Removing two thirds of the short material cut the provider-reported input by a tenth in batch 1 and by half in batch 2, whose CLI sent less of its own material; on the traces, by half to four fifths & Both batches \\
\botrule
\end{tabularx}
\end{table*}

The guidance qualifies a recent finding: on SWE-bench Verified, hiding old observations worked as well as summarizing them and cost less \citep{lindenbauer2025complexitytrap}. Our trace cases point the same way for evidence that recurs, although we measure retention and that study measured task success: under a proportional budget, positional truncation kept most of the evidence phrases in the very trajectories that study released, and the model-written summary kept a quarter or less. Our authored cases show where a positional heuristic fails: where the decisive evidence occurs once, in the middle.

\subsection{What the second batch confirmed and what it did not}\label{sec:confirmed}

Batch 2 was run under a frozen taxonomy and six written predictions, and Section~\ref{sec:batch2} gives the outcome and Section S12.3 every prediction in detail. Three results stand. The order of the five methods shared with batch 1 reproduced under a different CLI version, two different models and five repetitions, exactly on the nine short cases and with one adjacent swap over all 17; in one model of both batches the four answering configurations ordered the methods identically. The two predictions about the small groups, structured records and dispersed facts, held on quality in every case, though not on retention, so they are consistent with the taxonomy and not confirmed as written. The two agent models answered in the same order from the same compressed contexts, and the gap between them, about 0.06 in quality, was smaller than the gap between full context and the best compressor on the short cases. One prediction was inconclusive and two did not hold. The prediction that a marker filter beats positional truncation on marked material was inconclusive once the eight traces, where the decisive identifiers recur, joined the group; the prediction that the two arms would differ by less than 0.05 was not supported, by about a hundredth; and the prediction that a model-written summary would do best on dispersed facts failed, with or without the keyword list, because the summaries dropped more of the dispersed phrases than the selective filter did.

\subsection{Scoring with or without judges}\label{sec:scoring}

The lexical scorer and the judge panel agree on the method order, so either can rank methods on these cases. They disagree on levels, and the disagreement is not random: the lexical rule credits generic wording, most under the method that loses the most evidence, and a lexical answer score of about 0.7 on dispersed facts corresponds to a judge score of under 0.5. Absolute levels matter for a deployment decision, so we report both and treat the lexical score as a reproducible lower-cost screen. The threshold of the lexical rule moves levels and over-credit, not the order, and a higher threshold than ours agrees better with the judges, so a team that adopts the rule should calibrate it on a judged sample before trusting its levels.

\subsection{What the design measures}\label{sec:worstcase}

The design measures the worst case. Each runner answered in one turn, so evidence that compression removed was gone. A deployed agent can sometimes recover it by reopening the file or rerunning the test; there the cost of a lost phrase is an extra step, and for a single step our figures measure the loss with no chance of recovery; they do not bound multi-step effects, where repeated compaction or an invented identifier can make the loss larger. Where the material was transient tool output, or the budget allows no further step, the figures are the loss itself. In long runs no one else may ever see the removed material, so an agent that answers from a compressed context should leave a record of what was presented, what was removed, by which method, and how the answer was scored (Section~\ref{sec:rq4}). The compaction arm shows the same need from the other side: what one CLI kept can be read, what the other kept exists only in encrypted form, and the model's own account of what it had lost matched the measured loss in 35 of 85 runs, so the summary itself has to be logged. The design does not measure what compression does to the rest of an agent's run: whether the agent calls the right tool next, recovers from an error or completes the task. Those outcomes need an executable environment per case and a multi-turn agent, and studies of task success on SWE-bench Verified \citep{lindenbauer2025complexitytrap} measure them; our retention and answer scores locate the evidence whose loss such studies would observe, and the compaction arm, in which the agent's own tool compacts a multi-turn session, is the nearest the study comes to them.

%% file: sections/06-threats.tex
\section{Threats to validity}\label{sec:threats}

We organize the threats by the four classes of Wohlin et al.~\citep{wohlin2012experimentation} and state the mitigation for each.

\textbf{Construct validity.} Lexical scoring over-credits generic wording and misses paraphrase. We mitigate it with a judge panel blind to the labels, from four model families, with a direct test of whether a surviving phrase predicts a credited element (Section~\ref{sec:validity}), and we report both scores; the judges are themselves models, and their check against human reading is a review of a sample, not an independent rating. The two raters saw the panel's verdict on each element and overturned 2.8 percent each, but a reviewer who must act to reject a shown verdict tends to accept it, the two rarely overturned the same element (Cohen's $\kappa$ 0.20 on the overturn marks), and the first pass of one rater, which matched every shown verdict, was set aside and repeated against the protocol (Section S13); this is the clearest limit on the construct claims. We wrote six of the fixtures and all batch-1 gold sets, and the batch-2 judges agreed with each other less closely than the batch-1 judges did ($\alpha$ 0.81 against 0.92; Section S6). Verbatim retention undercounts compressors that rewrite phrases; we add fuzzy retention (Section~\ref{sec:metrics}). Gold phrases for the nine short cases were written by us; for the trace cases a rule derives them from the benchmark instance, and the rule has weak spots: the visible test is a proxy for the hidden one (in \casecode{T2} it occurs only in a test the agent wrote), and the first error line need not be decisive (bare assertions in \casecode{T4} and \casecode{T8}, a test outside the target set in \casecode{T5}, errors the agent caused in \casecode{T3} and \casecode{T6}). Token counts depend on the counter; we name the counter, report a \texttt{cl100k\_base} sensitivity pass, and record the counter in every batch-2 record. Edge truncation is recognizable to a judge from its shape, and runner style cannot be hidden; both limits are stated in the rubric.

\textbf{Internal validity.} The prompt named the compression method, so a runner could condition its caveats on the label. We kept the prompt byte-identical in batch 2 for comparability and report acknowledgment only as a diagnostic outside $Q$. The rule-based filters read the case keyword list, which we wrote with the batch-1 cases and which a rule derives from the gold set on the traces, so their retention is an upper bound for filters of their kind; the batch-1 model-based conditions saw neither task nor keywords, and batch 2 gives the keyword-aware summary the same list (Section~\ref{sec:conditions}). Section S9 of the supplement tests that bound by rerunning both filters with keywords taken from the task statement alone, over budgets from 10 to 70 percent of each case: on the short cases the task-statement lists keep about a tenth less of the evidence at the article's budget and still about a quarter more than random lines; on the traces they keep as much as the article lists or more. The workload grouping was derived after batch 1 and frozen, with its assignment rule, predictions and sensitivity analyses, before any batch-2 run (Section~\ref{sec:stats}); the frozen text admits two readings at three points, and Section S12.3 reports both. Fuzzy retention was adopted after the compress-only outputs existed, which is why we report it beside verbatim retention, never instead of it. The two batch-2 arms differ in more than the model weights: the smaller model used extended thinking in every run and the larger in none, under the CLI's defaults, so the tier contrast is a contrast between default configurations. The compaction feasibility runs showed two confounds, re-attachment of the decisive file and answers before the task turn; the batch-2 protocol delivers material through a one-shot tool, one part per turn, and records early answers as an outcome instead of rerunning them.

\textbf{External validity.} The cases are nine short cases, six of them authored, and eight traces, and each runner answered in a single turn from the compressed context, so the runs model only the step after compression; the long-run evidence is the trace cases and the compaction arm. The eight trace cases add real agent output, but they come from one source, SWE-bench Verified, one agent and one model, and 20 of the 33 eligible instances come from one repository; traces of other kinds of work, such as web navigation or data analysis, carry fewer recurring identifiers, so the advantage of edge truncation on traces is the first result we expect to change there. The release accepts any trajectory for which a gold rule can be stated, so other sources can be added in the same terms. All eight fall in the marked group, so the structured-records and dispersed-facts groups remain at two and four cases even in batch 2. The trace cases and the three public excerpts are public material that the runner and judge models may have seen in training \citep{sainz2023contamination,aleithan2024swebenchplus}, so a runner could answer from memory rather than from the compressed context; we ran no no-context baseline and state the exposure as a limit. The dispersed-facts group holds all three public excerpts, so origin and evidence form are confounded in batch 1 (structured preservation scored 0.917 on the authored cases and 0.688 on the public excerpts). Results may differ with other model families, versions, settings and scaffolds, and batch 2 used one CLI. We test one learned token pruner and one summarizer under two prompts; ACON and proxy-mode engines are not implemented.

\textbf{Conclusion validity.} The joint model of both batches cannot separate a batch from its answering configuration, because no configuration ran in both; it compares methods within configurations, and on the shared cases the configurations did not change their order. Nine cases and three repetitions gave batch 1 little power: no contrast survived Holm adjustment, and mixed models with nine clusters are approximate. Batch 2 has 17 cases and five repetitions, and there the contrast of full context against every compressor survives Holm adjustment over all 28 pairs, as do two of the nine contrasts between a rule-based filter and a model-based compressor, while the contrasts among the rule-based filters, among the model-based compressors, and between edge truncation and the filters do not (Section S12.3); we rest conclusions on effect sizes and case-level bootstrap intervals and report every test. Bootstrap intervals over 9 or 17 cases are percentile intervals; Section S3 reports bias-corrected intervals beside them for the main contrasts. The LLM summary was not deterministic at temperature 0, so its compress-only numbers carry sampling variability that one draw does not show; batch 2 rests on one frozen draw per cell (Section~\ref{sec:provenance}).

%% file: sections/07-conclusions.tex
\section{Conclusions}\label{sec:conclusions}

Two batches of agent runs, 1,630 in all, answer the four questions as follows.

RQ1. Every compressing method removed about two thirds of the case material, and what that saved in the request depended on the tool and on the material: a tenth of the provider-reported input under one CLI version, half to four fifths under a later one.

RQ2. Which method kept the evidence depended on where the evidence sat, and the dependence reproduced on answer quality. A filter that looks for markers kept marked logs and code; preservation of whole records kept structured records; no method we tested kept more than about two thirds of the facts spread through prose, and full context beat every rule-based compressor on each of those cases, as predicted before the second batch ran. On public agent trajectories, where the decisive identifiers recur, even cutting the middle kept most of them, as long as the budget grew with the trace; under a fixed cap no method kept half of the phrases. On the short cases the learned token pruner kept the fewest phrases verbatim of any method but edge truncation; the summaries copied marked and structured evidence in full, lost most of the trace evidence and added identifiers the source never contained. Of six predictions frozen before the batch, one held as written, two held on quality but not on retention, one was inconclusive and two did not hold.

RQ3. The two agent tools of batch 1 answered alike from the same compressed context, within a few hundredths for every method under both scorers. In batch 2 the two model tiers under one tool differed by 0.04 to 0.08 in quality, depending on the method, less than the cost of any compressor on the short cases; analyzed together, the four configurations of the two batches ordered the methods identically on the cases they share; the smaller model also used extended thinking in every run, which the record exposed and the comparison must carry.

RQ4. Others can check such an experiment only when every run records what the agent saw, what was removed and by which method, the tool and model identifiers as the provider returned them, the token counter and the scoring rule. Those records let every batch-1 answer be rescored and judged after the fact and exposed a configuration difference between the two arms. For compaction inside the tool, that needs a summary the tool is willing to show, which one of the two tools provides; over all 17 cases its compaction kept 0.78 of the gold phrases verbatim and 0.89 under fuzzy matching, with answer coverage 0.94 against 0.99 without compaction (Section~\ref{sec:compaction}).

A panel of model judges, blind to the labels, returned the same order of the methods and scored the batch-1 answers lower than the lexical rule, most where that rule had rewarded generic wording; their credit followed the survival of an element's identifier almost one to one, the association the article's thesis predicts.

The benchmark is released as a protocol, 17 cases with their gold sets, a frozen taxonomy with its predictions and their outcomes, and the records of every run. With it, a team can measure its own compressor on its own material in the same terms.

%% file: sections/08-backmatter.tex
\section*{Data availability}

The data and code packet for this article is available through a view-only link, \url{https://osf.io/s8mvg/?view_only=5d3d340d160d4fb19d61da4fdab86ddb}. It holds the fixtures and gold files of all 17 cases, the derivation records of the trace cases, the frozen taxonomy note of Section~\ref{sec:stats} with its SHA-256, the prompts, compressed contexts, answers and run records of both batches and of the compaction arm, the judge rubric, blinded items and scores, the materials and ratings of the human review (Section S13), the analysis scripts, figures and checksums; it excludes credentials, local paths, host and user identifiers and any raw log that still carries account details. The trace cases derive from a public dataset under the Apache-2.0 license, from Apache-2.0, BSD and MIT upstream projects only. The case set and the harness are versioned together: a new case enters with its gold file and a derivation record, a new compressor as an adapter that applies identically for every runner (Section~\ref{sec:conditions}).

The supplementary material after the references holds, in thirteen sections, the construction of the trace cases (S1), the judge rubric (S2), the statistical procedures (S3), the run record (S4), the compaction feasibility runs (S5), the frozen taxonomy note with the batch-2 detail (S6), the runner comparison (S7), the full tables (S8), a budget sweep with gold-blind filters (S9), the closest prior evaluations (S10), the numbers behind the text (S11), the detailed results behind Section~\ref{sec:results} (S12) and the human review of the judges' verdicts (S13).

\section*{Declaration of competing interest}

The author declares no competing financial or personal interests, and no advisory, employment, funding or code-contribution relationship with the Headroom project or with the providers of the runner, compressor and judge models; Headroom was examined only as released open-source software, and no vendor supported this study.

\section*{CRediT authorship contribution statement}

Anton Sokolov: Conceptualization, Data curation, Formal analysis, Investigation, Methodology, Project administration, Resources, Software, Validation, Visualization, Writing -- original draft, Writing -- review and editing.

\section*{Funding}

This work was co-funded by the European Union. The funder had no role in the design of the study, in the analysis or in the decision to publish. No other funding was received for this work.

\section*{Ethical statement}

No ethical approval was required. The study used fixtures written for the study, frozen public excerpts and public agent trajectories under an open license; it involved no private operational data, credentials or nonpublic user records. Two raters, neither an author, reviewed model-written answers on a web form that asked for no name and recorded only a rater code, the ratings and an optional note.

\section*{Declaration of generative AI and AI-assisted technologies}

\textbf{Generative-AI assistance.} The author used AI coding agents (Anthropic Claude Code and OpenAI Codex CLI) under the author's direction for unit testing, reference checks and language polishing. The runner and judge models studied in this article are objects of the experiment and are described in Section~\ref{sec:methods}. Answers were scored by the lexical rule, a script, and by the judge models of Section~\ref{sec:judges}, and by no other AI tool. All claims, results, design decisions, and references are the author's own and verified by the author, who takes full responsibility. Reported per COPE and ICMJE recommendations.

\section*{Acknowledgments}

None.

\label{refs:start}
\bibliographystyle{plain}
\bibliography{references}